\documentclass[
superscriptaddress,
twocolumn,
 amsmath,amssymb,
 aps,
 pra,
]{revtex4-1}

\usepackage{graphicx}
\usepackage{amsmath}
\usepackage{bbold}
\usepackage[T1]{fontenc}
\usepackage{xcolor}
\usepackage{hyperref}

\newcommand{\beq}{\begin{equation}}
\newcommand{\eeq}{\end{equation}}
\newcommand{\beqs}{\begin{equation*}}
\newcommand{\eeqs}{\end{equation*}}
\newcommand{\beqa}{\begin{eqnarray}}
\newcommand{\eeqa}{\end{eqnarray}}
\newcommand{\beqas}{\begin{eqnarray*}}
\newcommand{\eeqas}{\end{eqnarray*}}
\def\bals#1\eals{\begin{align*}#1\end{align*}}
\def\bal#1\eal{\begin{align}#1\end{align}}

\newcommand{\bcent}{\begin{center}}
\newcommand{\ecent}{\end{center}}

\newcommand{\bitem}{\begin{itemize}}
\newcommand{\eitem}{\end{itemize}}

\makeatletter
\newcommand*\bt{\mathpalette\bt@{.7}}
\newcommand*\bt@[2]{\mathbin{\vcenter{\hbox{\scalebox{#2}{$\m@th#1\bullet$}}}}}
\makeatother

\makeatletter
\newcommand*\ct{\mathpalette\ct@{.7}}
\newcommand*\ct@[2]{\mathbin{\vcenter{\hbox{\scalebox{#2}{$\m@th#1\circ$}}}}}
\makeatother

\begin{document}

\title{Nonlinear electronic stopping power of a classical electron in LiF}

\author{Nuria Santerv\'as-Arranz}
\affiliation{CIC Nanogune, Tolosa Hiribidea 76, 
              20018 San Sebastian, Spain}
\affiliation{Departamento de Pol\'{\i}meros y Materiales Avanzados, 
University of the Basque Country (UPV/EHU), 20018 San Sebasti\'an, Spain}              
\author{Guerda Massillon-JL}
\affiliation{Instituto de F\'{\i}sica, Universidad Nacional 
             Aut\'onoma de Mexico, 04510 Mexico City, Mexico}
\author{Alfredo A. Correa}
\affiliation{Quantum Simulations Group, Lawrence Livermore 
             National Laboratory, Livermore, 
             California 94550, USA}      
\author{Emilio Artacho}
\affiliation{CIC Nanogune, Tolosa Hiribidea 76, 
              20018 San Sebastian, Spain}
\affiliation{Donostia International Physics Center (DIPC), Paseo Manuel
             de Lardiz\'abal 4, 20018 San Sebastian, Spain}              
\affiliation{Ikerbasque, Basque Foundation for Science, 
              48011 Bilbao, Spain}             
\affiliation{Theory of Condensed Matter,
             Cavendish Laboratory, University of Cambridge, 
              J. J. Thomson Ave, 
             Cambridge CB3 0US, United Kingdom}

\date{\today}

\begin{abstract}
  Low-energy secondary electron projectiles play a key role in 
radiation-induced damage to biological tissue and material 
systems.
  Widely used simulation models that accurately describe 
high-energy electrons are based on linear-response and 
fail to capture nonlinear effects, which are important 
at lower energies, especially around the Bragg peak.
  Conventional simulations of electronic energy transfer using
constant-velocity real-time time-dependent density functional 
theory capture these effects but do not account for the 
finite mass of the projectile, giving rise to electronic 
stopping power, \(S_e\), overestimation for light 
projectiles.
  In this work, we present a method to extract \(S_e\)
from the Ehrenfest dynamics of a classical electron 
projectile accounting for both nonlinear and finite-mass 
effects.
  We test the method for an electron traversing bulk lithium 
fluoride, of relevance in dosimetry.
  The Bragg peak shifts by 30\% to higher velocity and
increases by 10\% in the maximum value for \(S_e\) 
when compared with linear-response results.
  Finite-mass effects bring the  \(S_e\) peak 
down by 15\%, and the Bragg peak velocity up by nearly 50\%. 
  Comparing the obtained first-principles penetration depth 
with linear response-based calculations reveals that nonlinear 
effects decrease the 
penetration of the projectile by 3 nm.
\end{abstract}


\maketitle

\section{Introduction}

  The energy a charged particle transfers to the medium through 
which it travels is a central topic in fundamental non-equilibrium 
physics, with important implications across a wide range of applied 
research areas~\cite{Correa2018, sigmund2014, Massillon2021}.
  Accurately quantifying that energy is essential for 
applications in fields such as radiotherapy
\cite{jakel2020physical, tommasino2015proton} and 
space exploration~\cite{ferrari2009cosmic, durante2011physical,
maalouf2011biological, walsh2019research}.
  As a projectile passes through a medium, it continuously 
transfers energy to the target nuclei and electrons 
\cite{Correa2018}. 
  The energy loss per unit path length of the projectile, 
the stopping power, is commonly separated into its nuclear
component, \(S_n\), especially relevant for 
low-velocity heavy particles 
giving rise to mostly adiabatic radiation cascades,
and the electronic contribution, \(S_e\), 
caused by projectile-electron interactions resulting 
in electronic excitation and emission.

  During the passing of primary ion projectiles, low-energy 
secondary electron projectiles are generated~\cite{Huerta2023}, 
which play a crucial role in radiation-induced damage in biological tissue~\cite{sanche2002nanoscopic, denifl2012role} as well as in 
physical systems.
  The description of radiation cascades with secondary
electrons in e.g. radiotherapy contexts is traditionally
based on Monte Carlo (MC) simulations where the particle 
trajectories are followed through stochastic scattering events
\cite{tran2024review} using scattering cross
sections and stopping power data as obtained from linear 
response techniques \cite{garcia2017inelastic}.
  These are suitable at high velocities since target electrons 
do not have enough time to respond to the passing projectile, 
thereby representing an effectively small perturbation.
  In the high-energy regime (\(>10~\mathrm{keV}\)), 
\(S_\text{e}\) is usually obtained from the well-established 
Bethe equation~\cite{Seltzer1982, castillo2021stopping, 
emfietzoglou2005complete, koval2022inelastic, 
peralta2022stopping}.
  Linear-response techniques with more explicit
treatment of the host electrons' response can push the
reliability of such techniques down to lower projectile energies 
(\(\sim 1~\mathrm{keV}\), \(v\sim 8.5~\mathrm{a.u.}\)). 
  Efforts have been made to calculate \(S_\mathrm{e}\) in the low-energy 
range for electrons in several media through the combination 
of experimental optical data (i.e., zero momentum transfer, \(q\)) 
with a theoretical dielectric function, considering different
approaches~\cite{penn1987electron, Tanuma1991, Varea2005, Dimitri2007, 
Shinotsuka2012, Shinotsuka2015,Dimitri2017, castillo2021stopping}. 
  Among most robust is the Full Penn Algorithm (FPA)~\cite{penn1987electron, 
Shinotsuka2012, Shinotsuka2015}, which extends the experimental 
optical data ($q=0$) to $q\neq 0$, and integrates the energy loss over 
$q$ and $\omega$, including the plasmon energy, \(\omega_\text{p}\).
The same linear-response formalism has been used in Scanning Electron Microscopy (SEM), Transmission Electron Microscopy (TEM), and Electron Energy Loss Spectroscopy (EELS)~\cite{egerton1996electron}, to describe electron inelastic scattering and evaluate secondary electron yields in solids, reporting sub-nanometer agreement with experiments~\cite{Villarrubia2015}.
  Linear-response approaches, generally, break down at intermediate 
and low velocities, particularly around the Bragg peak 
(\(\sim 100~\mathrm{eV}\), \(v\sim 3~\mathrm{a.u.}\)), where nonlinear effects 
become significant~\cite{chatzipapas2020ionizing,
francis2011stopping, emfietzoglou2005complete, shukri2016ab,
emfietzoglou2009dielectric}.
  A realistic description of the electronic stopping 
process of secondary electron projectiles at velocities around
the Bragg peak while at the same time considering full scattering with ions is still lacking ~\cite{chatzipapas2020ionizing}
and is the focus of this paper.

In recent years, real-time time-dependent density 
functional theory (rt-TDDFT) has significantly contributed 
to the description of electronic stopping processes across a 
broad range of projectiles and  velocities, extending well 
beyond the linear response regime~\cite{Correa2018}.
  Most of the existing studies based on this approach 
have focused on solid-state materials~\cite{Pruneda2007, 
Zeb2012, Schleife2015, Ullah2015, Ullah2018, maliyov2018electronic, 
koval2020ab, massillon2025anomalies}, including LiF.
  Since the discovery of its thermoluminescent properties in the 
early 1950s \cite{Daniels1953}, LiF has been extensively studied 
as a prototypical wide-bandgap insulator.
  Due to its well-characterized electronic structure and 
technological relevance, LiF serves as a model system for 
fundamental investigations of radiation-matter interactions 
and is a widely used dosimetric material in medical, space, 
occupational, and environmental applications \cite{Massillon2007}.

  Many rt-TDDFT calculations of \(S_\text{e}\) assume that 
the projectile moves at a constant velocity \cite{Pruneda2007, 
koval2023nonlinear, koval2020ab, BinGu2020, gu2022bragg}, 
which is equivalent to an infinite-mass projectile. 
  For ions, such an approach is sensible~\cite{Halliday2022}
due to the fact that their slowdown is barely noticeable in the 
time scale of the simulations and allows a very clean definition 
of the velocity dependence of \(S_\text{e}\).
Linear-response calculations are also based on a 
constant-velocity perturbation, but the finite mass of 
the projectile can be re-introduced through integration 
limits~\cite{emfietzoglou2005complete}.
This possibility, which is particularly important for 
small-mass projectiles like electrons, is not available for 
constant-velocity rt-TDDFT.
  Consequently, overestimation of \(S_\text{e}\) is expected 
and observed \cite{koval2023nonlinear} for electron projectiles 
using that infinite-mass approach. 

  In this work, we propose a method for computing \(S_\text{e}\) 
within rt-TDDFT that considers the nonlinear response, the 
finite mass of the projectile, and the scattering with target nuclei.
  We apply it to a \emph{classical} electron 
propagating through bulk LiF and analyze its trajectory for 
different initial velocities and propagation directions to 
obtain \(S_\text{e}\) from first principles without resorting
to linear response or infinite mass.
  We show below how the \(S_\text{e}(v)\) curve is affected by 
both nonlinear and finite-mass effects by comparing our results 
with those of studies assuming either approximation, and how it 
affects the ab initio estimates of electron propagation ranges 
(projectile penetration). 

\section{Method}

  Real-time time-dependent density functional theory (rt-TDDFT) simulations 
were performed using the open-source code Qball~\cite{QBALL, Draeger2017}, 
which uses plane waves as basis set.
  A plane-wave kinetic-energy cutoff of 100~Rydberg was used.
  In this framework, the dynamics of the target electrons induced by the 
motion of charged projectiles is described by the time-dependent Kohn-Sham 
(KS) equations \cite{kohnsham}.
  The interaction between valence electrons and ionic cores was represented 
using optimized norm-conserving Vanderbilt (ONCV) pseudopotentials 
\cite{Hamann2013}, with 3 and 7 valence electrons for Li and F, respectively.
  The electron projectile is considered classically, using the local 
repulsive Coulomb pseudopotential described in Ref.~\cite{massillon2025anomalies}, 
and followed its classical dynamics as given by the Ehrenfest forces 
and the electron mass.
  Exchange-correlation effects among target electrons were treated 
using the adiabatic Perdew-Burke-Ernzerhof (PBE) generalized gradient 
approximation \cite{Perdew1996}.
  The PBE functional is known to underestimate the band gap of insulating 
materials \cite{Perdew1996, mori2008localization, cohen2008fractional}, 
which should affect \(S_\text{e}\) for \(v~\lesssim 1\) a.u., which 
corresponds to the electron's kinetic energy equal to the LiF's band gap.
\footnote{The difference between LiF's \(13.6~\mathrm{eV}\) 
experimental band gap (including the exciton state) and the 
\(9~\mathrm{eV}\) of the PBE prediction is significant, but the 
induced deviation in stopping power is expected to be of little 
significance for velocity sufficiently above the expected threshold 
\cite{Ullah2015}.
  The quoted \(v= 1~\mathrm{a.u.}\) corresponds to the threshold 
given by the experimental band gap of \(E_\text{g} = 13.6 \) eV.} 

  The KS electronic wave functions for the target's electrons
were propagated using the enforced time-reversal symmetry
algorithm~\cite{Castro2004}.
  All the calculations used a time step of \(\Delta t = 3.124 
\times 10^{-3}~\mathrm{a.u.}\) (\(0.076~\mathrm{attoseconds}\)), as in Ref.~\cite{massillon2025anomalies}.
A pristine \(3\times3\times3\) LiF supercell containing 
216 atoms with a lattice constant of 4.028~\AA\ was used.

\begin{figure}[t]
\includegraphics[width=0.5\textwidth]{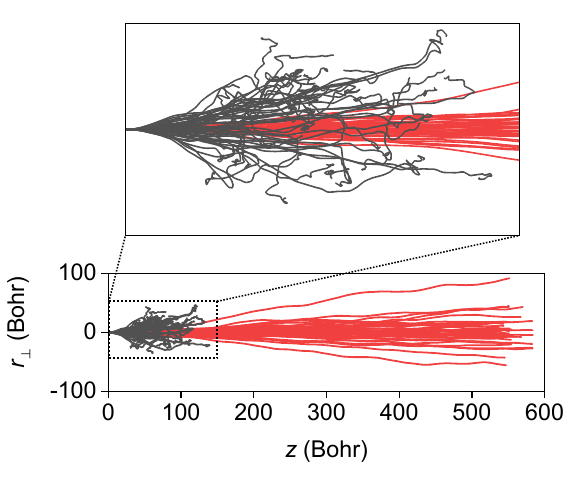}
\caption{2D projection of individual electron trajectories.
  They all start at the same initial position with the same 
initial velocity, but with different initial directions.
  The horizontal axis represents the initial propagation direction, 
\(z\), while the vertical axis represents a direction perpendicular 
to the initial propagation direction of each trajectory, \(r_\perp\).
  Red lines correspond to \(v_0=10.5~\mathrm{a.u.}\) and black 
lines (more clearly visible in the inset) to \(v_0=5~\mathrm{a.u.}\)}
\label{fig:penetracion}
\end{figure}

  To account for finite mass effects, we include the exact mass of 
the electron, \(m_\text{e}= 1~\mathrm{a.u.}\) (\(=5.447\cdot 10^{-4}~\mathrm{a.m.u.}\)), for the projectile 
and define only the projectile's initial velocity, rather than 
forcing it to move at a constant velocity at later times.
  Ehrenfest dynamics is then followed by the projectile as a classical
particle and target electrons as quantum particles.
  The momentum transferred to the nuclei is negligible since 
the mass of an electron is much lower than that of the nuclei; 
in any case, in our calculations, we allow the nuclei of the 
target material to move as well.

  The classical description of the projectile implies that its quantum 
effects, including indistinguishability (exchange with target electrons) 
and the projectile's quantum interference effects, are neglected.
  For this reason, our approach is expected to remain valid only above a certain electron kinetic energy.
  The LiF excitation gap (including excitonic states) defines a low-$v$ 
threshold below which the projectile cannot transmit energy to the host
electrons. 
  It corresponds to a projectile velocity close to \(1~\mathrm{a.u.}\),
which defines the velocity scale at or below which the physics is 
dominated by quantum effects.

  Channeling simulations, in which the projectile moves along selected
crystallographic directions, underestimate \(S_\text{e}\).
This highlights the importance of accounting for the dependence of \(S_e\) on the projectile's trajectory and introduce 
some form of sampling.
In first-principles simulations, sampling this configurational 
space 
is challenging because 
supercells with only a few hundreds of atoms can represent only 
short segments of much longer and complex trajectories, including 
rare close collisions and abrupt deflections \cite{rutherford}. 
  Some strategies to obtain a \(S_e\) as comparable as 
possible with experimental results while maintaining an affordable 
computational cost include using an incommensurate trajectory 
with the supercell \cite{Schleife2015} or using a trajectory 
pre-sampling scheme to geometrically select a small set of 
short trajectories to accelerate the convergence of the averaged 
\(S_e\)~\cite{BinGu2020, kononov2023trajectory}.

  Since 
Ehrenfest trajectories for electrons are not rectilinear but
rather quite complex, with deflections and close collisions,
they are therefore not suitable to the mentioned averaging 
techniques.
  We thus use a different strategy.
  For all the calculations, we always place the projectile 
in the initial position described in Ref.~\cite{massillon2025anomalies}. 
  Then, for each initial velocity, we calculate 60 different 
trajectories by launching in the 60 different initial directions
given by the truncated icoshahedron of fullerene-$C_{60}$.
\footnote{Starting from randomly generated initial positions
would enlarge the sampling but at a considerable cost, since
the variability of the potential energy associated to different
initial positions would need to be averaged out. Starting from
one isolates the variability due to trajectory but from the same 
initial energy.}.

  Fig.~\ref{fig:penetracion} shows the 2-dimensional projections 
of all the individual trajectories of the electron for an initial 
velocity \(v_0=10.5~\mathrm{a.u.}\) (red curves) and 
\(v_0=5~\mathrm{a.u.}\) (black curves).
  The horizontal axis represents the initial propagation direction 
of each trajectory, \(z\), and the vertical axis represents a 
perpendicular direction to \(z\), \(r_\perp\).
For each trajectory, \(r_\perp\) was defined as the cross product of \(z\) and the displacement vector connecting the projectile's initial position to its position at timestep 17500. This definition ensures that \(r_\perp\) is perpendicular to \(z\) while avoiding a vanishing cross product. The two vectors were then held fixed and used to project the three-dimensional trajectory of the projectile onto the \(z\)-\(r_\perp\) plane at each timestep.
As expected, the deflection is more pronounced for lower velocity,
but it should be noticed the magnitude of the deflection for 
$v_0=5$ a.u., which is a velocity still larger than the one for
the Bragg peak.

\begin{figure}[t] 
\includegraphics[width=0.42\textwidth]{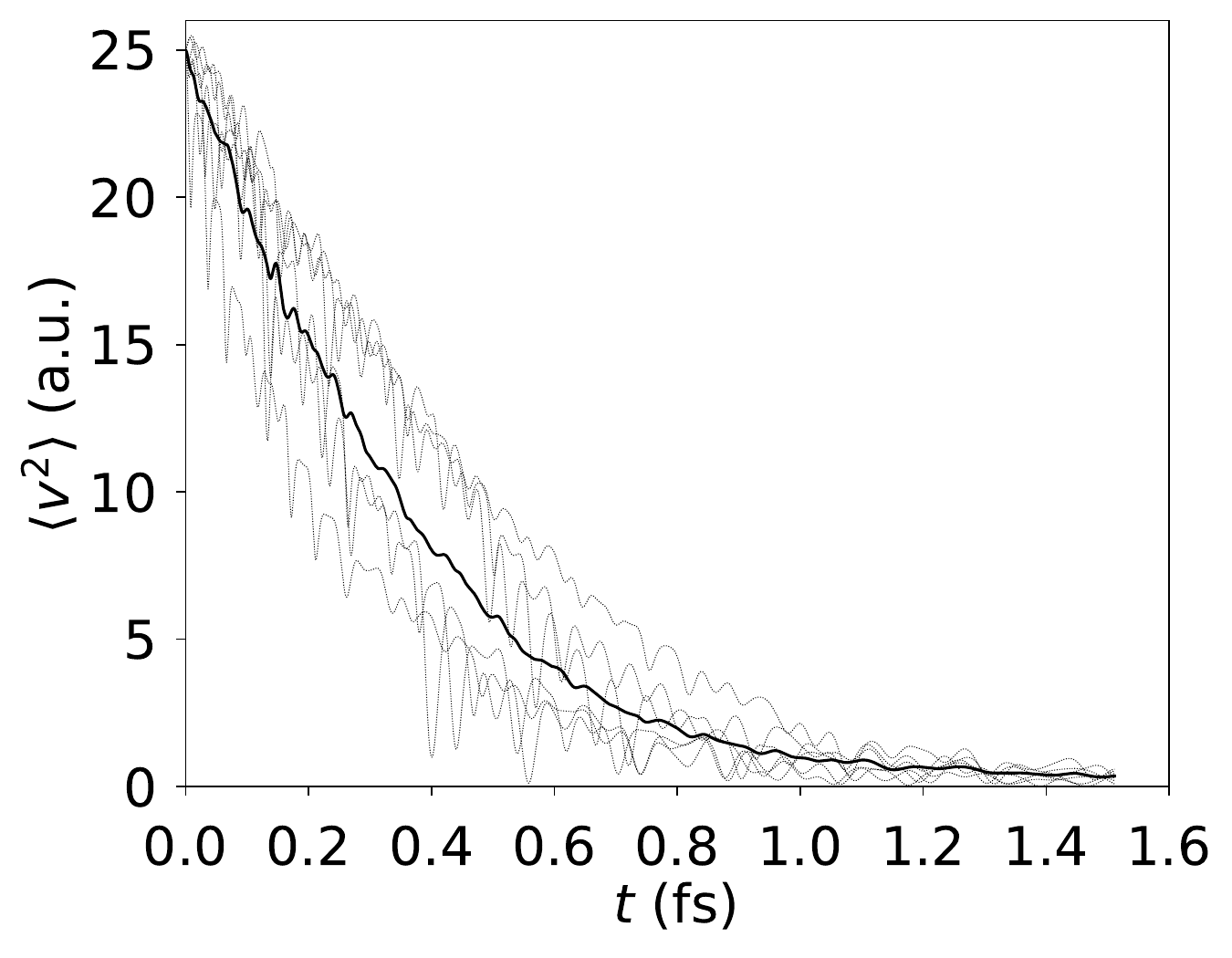} 
\caption{Velocity squared of the projectile as a function of 
time for $v_0=5$ a.u. Lighter, dotted plots: Individual trajectories. 
Black solid line: Average of 60 trajectories starting at the 
same initial position with the same initial velocity 
but moving in different initial directions.}
\label{fig:v2t}
\end{figure}

Towards obtaining $S_e(v)$, Fig.~\ref{fig:v2t} shows 
how the velocity squared of the projectile, $v^2$, diminishes 
over time for an initial velocity $v_0=9$ a.u. 
  The lighter, dotted plots correspond to individual trajectories. 
  They show pronounced dips, which occur when the projectile 
passes near a nucleus, its potential energy increasing while 
its kinetic energy decreases. 

  The black solid line represents the average of the 60 
trajectories at any time plotted against time, $\langle v^2\rangle(t)$.
  It decreases from $v=\sqrt{\langle v^2\rangle}=5$ a.u. to almost 0 a.u. 
in just 1 fs, showing the very effective dissipation for the
light projectile.
  We then obtain the mean electronic stopping power as
\beq
\label{eq:se}
S_e = - \frac{dE}{dr} = - \frac{1}{v(t)}
\frac{d}{dt}\left [\frac{1}{2}m v^2(t) \right],
\eeq
where $dE/dr$ is the derivative of the kinetic energy 
of the projectile, $E$, as a function of the distance that 
it travels through the material, $r$, $m$ is its mass, and
$v=\sqrt{\langle v^2\rangle}$.
The remaining noise is smoothened away by the 
convolution with a gaussian.
Between 0.2 and 0.3 fs at early and late times 
are then removed to eliminate the effects introduced 
by the convolution procedure. 
  Removing those edges also helps eliminating effects
due to the sudden onset of motion \cite{santervas2025excess} 
and cell re-entering effects \cite{Correa2018}.
Knowing $S_e(t)$ and $v(t)$, plotting one versus the
other parametrically on $t$ gives $S_e(v)$.

\section{Results and discussion}

\begin{figure}[t] 
\includegraphics[width=0.42\textwidth]{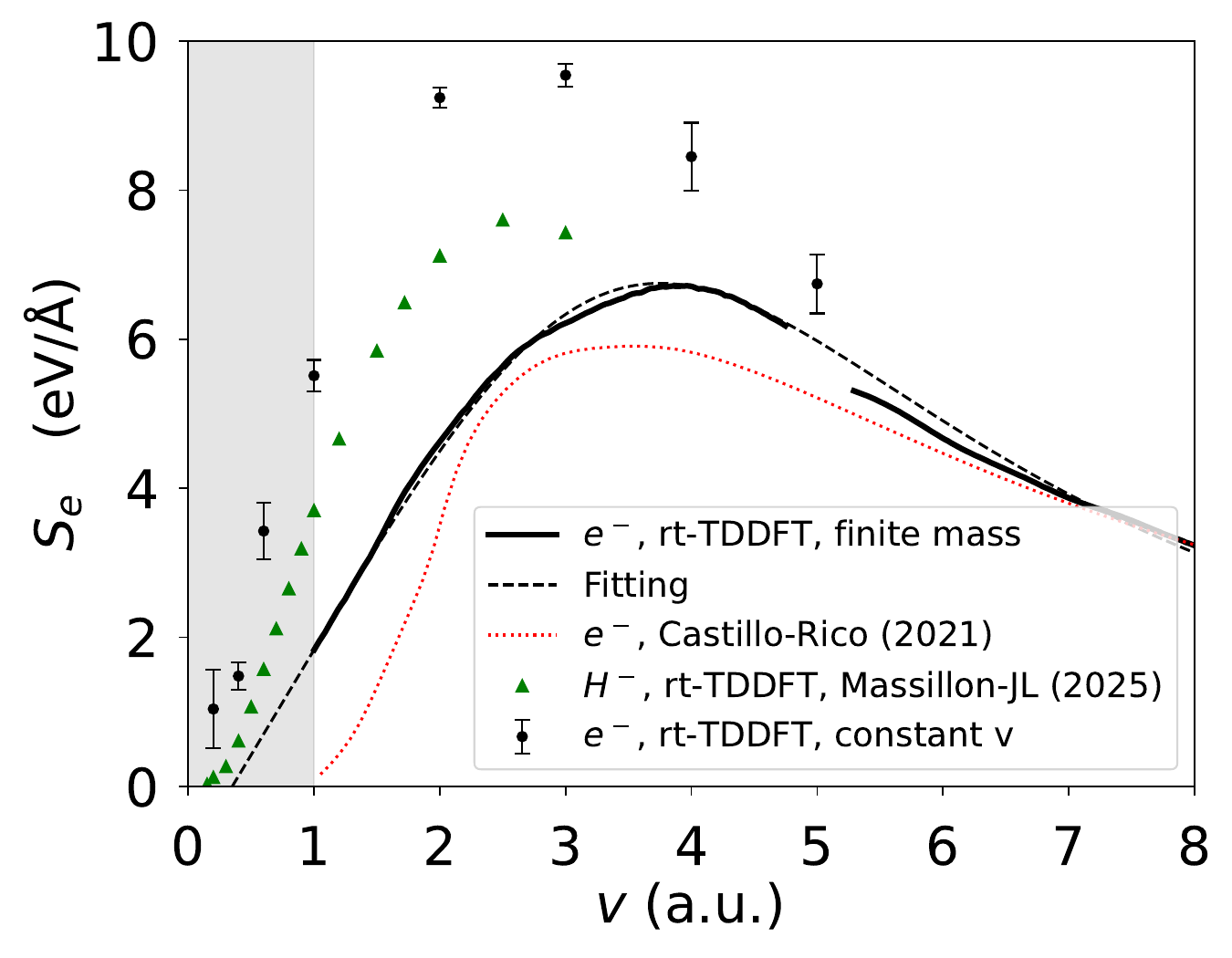} 
\caption{$S_e(v)$ of an electron
in LiF.
  Black solid lines: Calculated using the method proposed
in this work.
  The two pieces correspond to runs with starting velocity
$v_0=6$ a.u. and 9 a.u.
  Dotted red line: Results obtained by Castillo-Rico et al. 
\cite{castillo2021stopping} using linear response within a
full Penn model. 
  $S_e$ for a $-e$ charged particle with infinite mass in LiF
is shown for an incommensurate straight trajectory 
\cite{massillon2025anomalies}  used as averaging technique
\cite{Schleife2015} (green triangles) and for an average of 
rt-TDDFT straight trajectories in the directions of the 
Buckminsterfuller truncated icosahedron (black dots; the 
errorbars indicate the standard deviation obtained from the 
sampling)
  Black dashed line: Fitted heuristic curve as described in 
the text. 
  Shadow: Range of velocities in which the projectile energy 
is lower than the target's excitation gap.}
\label{fig:Stopping}
\end{figure}

  Fig.~\ref{fig:Stopping} shows the $S_e(v)$ calculated 
with the rt-TDDFT proposed method (black solid line), 
which includes nonlinear and finite mass effects.
  It appears in two different segments corresponding
to two runs starting at different velocities.
  A simple fit of the results is presented as the 
black dashed line, reproducing the Bragg peak (where $S_e$ 
reaches its maximum) and decaying at high velocities 
as $1/v^2$, of the heuristic form
\beq
\label{eq:heuristic}
S_{e,fit} = S_B\frac{3^{1/\alpha}v_s}{(2+v_s^{3/\alpha})
^{1/\alpha}}
\eeq
being $S_B=6.75$ eV/\AA\ the height of the Bragg peak, 
$\alpha=1.15$ the parameter that controls its width, and
\beq
\label{eq:vs}
v_s = \frac{v-v_{th}}{v_{B}-v_{th}}
\eeq
with $v_{B}=3.75$ a.u. the velocity at the Bragg peak, 
and $v_{th}=0.35$ a.u. the threshold velocity, 
useful to reproduce the threshold behavior in insulators \cite{levine1982new, Bauer2009, Pruneda2007}. 
Even after removing the edges at late times, re-entry 
effects may still affect our calculations at long times, which 
corresponds with the lower velocity parts of the black solid segments, 
especially the one at higher $v$ (more re-entry) yielding a lower $S_e$ 
\cite{Correa2018}. 
  This could explain the lowering of $S_e$ with respect to 
expectation as the projectile slows down between 7 and 5 a.u. 

  We compare our results with those of 
Ref.~\cite{castillo2021stopping} (dotted red line), 
obtained within linear response using the full Penn 
model \cite{penn1987electron}. 
  The comparison shows that nonlinear effects increase the 
velocity of the Bragg peak by $30\%$, and the maximum $S_e$ by 
$10\%$, which is coincidentally close to the $9.69\%$ error observed in the 
experimental optical data used to calculate $S_e$ for 
LiF ~\cite{Flores2020} in Ref.~\cite{castillo2021stopping}.

  To analyze the importance of finite-mass effects in 
this system, we compared our findings with those reported in Ref.~\cite{massillon2025anomalies} (green triangles). 
  In that work, G. Massillon-JL \textit{et al.} calculated 
the $S_e$ of an antiproton in LiF with rt-TDDFT using the
same code, approximations, and pseudopotentials for both 
the target atoms and the projectile as in our study. 
  The only difference is that they used rt-TDDFT for 
constant velocity in straight trajectory, i.e., in 
the infinite projectile-mass limit (good approximation
for an antiproton) instead of our Ehrenfest dynamics with
$m_e$ as projectile mass for the electron. 
  Comparing to those results, finite-mass effects shift 
the Bragg peak to higher velocities by nearly $50\%$ 
and decrease the maximum $S_e$ by $15\%$. 
  This reduction could be underestimated, however, since the 
stopping power obtained in Ref.~\cite{massillon2025anomalies} 
was significantly smaller than the experimental results for 
antiprotons in LiF \cite{Moller2004}.

That discrepancy can possibly be attributed to trajectory 
sampling.
In Ref.~\cite{massillon2025anomalies}, $S_e$ was calculated 
using the incommensurate trajectory method \cite{Schleife2015}
to approximate the trajectory averaging implied in random 
electronic stopping power experiments. 
  This approach has been shown to underestimate $S_e$ in some
cases due to re-entering effects \cite{kononov2023trajectory, 
Correa2018}. 
  To evaluate the extent of this effect, we performed rt-TDDFT 
calculations using the same methodology as for the electrons, 
but for infinite mass.
  That is, an explicit average over trajectories launched
along the directions of the same truncated icosahedron used
for the electron calculations.
  The results are also shown in Fig.~\ref{fig:Stopping},
as black dots with error bars.
  A number of trajectories within the 60-element set were
thrown in random order, until the uncertainty of the 
average was as indicated in the error bars of the figure.
Taking these calculations as the infinite mass limit, 
finite-mass effects shift the Bragg peak to higher velocities 
by $\sim 25\%$ and decrease the maximum $S_e$ much more
significantly, by $30\%$.

Turning now to particle penetration, by considering 
$S_e$ as a function of the distance traveled by the projectile 
through the target, we can determine the total distance 
traveled before thermalizing in the material, $r$, 
given a specific initial velocity.
We assume that the electron stops (is thermalized) when its 
total velocity decreases to $v \sim 1$ a.u., for which the electron 
has a kinetic energy equal to the gap of LiF. 
For an initial velocity of $v_0=8$ a.u. and using our 
$S_e(v)$, the distance traveled is $r=19.0$ nm, which becomes 
$r=20.6$ nm when using the linear-response $S_e(v)$ of 
Ref.~\cite{castillo2021stopping}.
Assuming equal values of $S_e(v)$ in both cases for $v>8$ a.u.,
the difference in distance travelled until thermalisation would 
then be of 1.6 nm regardless of $v_0$.

  $S_e$ as presented in Fig.~\ref{fig:Stopping} was obtained 
as defined in Eq.~\eqref{eq:se}, with the velocity along the 
trajectory and no directional reference. 
  This makes sense for electrons as secondary projectiles 
since the important factor is the rate at which they transmit 
energy, independent of direction. 
  However, one may be interested in penetration, or how deep 
the projectile goes in the initial direction before being 
stopped, regardless of deflection (spread). 
  In that case, instead of evaluating the energy loss per unit 
path length traveled by the projectile, $-dE/dr$, we can 
calculate the energy loss along the initial propagation 
direction, $z$, as
\beq
\label{eq:sez}
(S_e)_{depth} = -\frac{dE}{dz}= -\frac{1}{\langle v_z\rangle}
\frac{d}{dt}\left [\frac{1}{2} m\langle v^2\rangle\right],
\eeq
where $\langle v_z\rangle$ is the average of the projectile 
velocity along the initial direction of motion.
  This technique enables us to calculate the penetration depth 
of electrons in LiF from first principles. 
  More usefully, how that penetration changes with respect to
conventional approximations.
  Using again $v_0=8$ a.u. as initial velocity, the penetration 
calculated that way reduces to 17.5 nm, which implies a correction 
of 3.1 nm smaller penetration for our estimate than for that
of linear-response \cite{castillo2021stopping}.
  Again this number would be the correction for any
initial velocity if the $S_e(v)$ curves coincide for $v>8$ a.u.  

\section{Conclusions and outlook}

  In conclusion, this work presents a method for calculating $S_e$ 
for light projectiles that includes nonlinear effects, 
the finite mass of the projectile, and scattering with 
target atoms within the framework of rt-TDDFT. 
  Earlier theoretical calculations for electron projectiles 
do not take these three factors into account simultaneously. 
Our results thereby provide a more accurate description of 
stopping processes at low energies for light projectiles.

  We applied this method to calculate $S_e$ for a classical 
electron in LiF. 
  It should provide an a priori more accurate description 
of $S_e$ in the Bragg peak region than existing state of 
the art calculations because it accounts for both nonlinear 
and finite-mass effects, which the other approaches do not 
consider simultaneously.

  Expressing $S_e$ as a function of the distance traveled by 
the projectile through the target, $r$, and along its initial 
propagation direction, $z$, allows us to determine the distance 
traveled by the electron before being thermalized and its 
penetration depth from first principles. 
  Comparing with linear response-based calculations reveals that 
nonlinear effects decrease the 
penetration by $\sim 3$ nm.

  Quantum effects of the projectile and the effect of its 
exchange with the target electrons were not included, and 
are expected to affect significantly at low velocities~\cite{nazarov2026stopping}, around
the shadowed region in Fig.~\ref{fig:Stopping}. 
  To properly calculate $S_e$ in that region, the quantum nature of the projectile must be considered.
The results of this study address the velocity window for velocities large enough that quantum effects are small, yet small enough that nonlinear effects cannot be neglected. The region of the Bragg peak is expected to fall within this window.\\

\begin{acknowledgments}
  The authors thank Runfeng Zhou and Sanaz Gerivani for 
technical help and Jorge Kohanoff for useful discussions. 
  They acknowledge the technical and human support provided by 
the DIPC Supercomputing Center and Miztli UNAM Mexico through 
grant ref. LANCAD-UNAM-DGTIC-334. 
  This project is partially supported by the European Commission 
Horizon MSCA-SE Project MAMBA (Grant No. 101131245) and 
PAPIIT-UNAM grant IN106825.
  NSA and EA acknowledge funding from the Spanish 
MCIN/AEI/10.13039/501100011033 (through grant PID2022-139776NB-C65, 
and a Mar\'{\i}a de Maeztu award to Nanogune, Grant CEX2020-001038-M).
  AAC work was supported by the Center for Non-Perturbative 
Studies of Functional Materials Under Non-Equilibrium Conditions 
(NPNEQ) funded by the Computational Materials Sciences Program of 
the US Department of Energy, Office of Science, Basic Energy Sciences, 
Materials Sciences and Engineering Division and performed under 
the auspices of the US Department of Energy by Lawrence Livermore National 
Laboratory under contract DE-AC52-07NA27344. 
  EA acknowledges funding from the United Kingdom's EPSRC 
(Grant EP/V062654/1), and the Basque Ikur HPC program, through a 
2023 Cotutelage grant.
\end{acknowledgments}

\bibliography{stopping}

\end{document}